\documentclass[]{pasj02}
\usepackage[switch,mathlines]{lineno}
\usepackage{amsmath}
\usepackage[normalem]{ulem}
\usepackage{xcolor}
\usepackage{color}

\definecolor{revisiongreen}{rgb}{0.0,0.45,0.0}

\jyear{2026}
\Received{}
\Accepted{}

\graphicspath{{./}{figure/}}

\begin{document}

\title{A mock-event framework for demodulation timing analyses: Reanalysis of a NuSTAR observation of 1E~1547.0$-$5408}

\author{
  Chushu \textsc{Qu},\altaffilmark{1}\altemailmark \email{sojo@g.ecc.u-tokyo.ac.jp}
  Kazuo \textsc{Makishima},\altaffilmark{2,3}
  Yudai \textsc{Suwa},\altaffilmark{1,4}
  and
  Teruaki \textsc{Enoto}\altaffilmark{5,6}
}

\altaffiltext{1}{Department of Earth Science and Astronomy, The University of Tokyo, Tokyo 153-8902, Japan}
\altaffiltext{2}{Department of Physics, The University of Tokyo, Tokyo 113-0033, Japan}
\altaffiltext{3}{Kavli Institute for the Physics and Mathematics of the Universe (WPI), The University of Tokyo, Chiba 277-8683, Japan}
\altaffiltext{4}{Center for Gravitational Physics and Quantum Information, Yukawa Institute for Theoretical Physics, Kyoto University, Kyoto 606-8502, Japan}
\altaffiltext{5}{Department of Physics, Kyoto University, Kyoto 606-8502, Japan}
\altaffiltext{6}{Extreme Natural Phenomena RIKEN Hakubi Research Team, Cluster for Pioneering Research, RIKEN, Saitama 351-0198, Japan}


\maketitle

\begin{abstract}
Hard X-ray pulsations of several magnetars were found to suffer a slow phase modulation, with a period $\sim 10^4$ times the pulse period.
This effect was interpreted as a possible signature of free precession of magnetically deformed neutron stars, and was suggested to provide a valuable probe of magnetic fields of order $10^{16}$~G hidden inside these objects.
However, it remained difficult to rigorously evaluate the statistical significance of the phase modulation, because the signal was identified through a search over many timing parameters.
A reanalysis of the 2016 April NuSTAR observation of the magnetar 1E~1547.0$-$5408, using separately reduced event data and independent timing software, reproduced the previously reported pulse-phase modulation in hard X-rays with a period of $\sim 36$~ks.
The probability that statistical fluctuations produce such a modulation signal was then evaluated using a Monte Carlo method.
We generated 1000 mock event lists that reproduced the rotational pulse period, an approximate pulse profile, the photon count, and the observing intervals of the real data, but contained no long-period modulation.
These mock events were analyzed in the same way as the real data, with the pulse significance measured by the $Z^2$ statistic.
We adopted the 8--21~keV band, in which the hard X-ray pulsation was the most significant among the hard bands examined, and seven harmonics in $Z^2$.
Under these conditions, the false-alarm probability, defined as the fraction of mock data sets that yielded a modulation in the 10--100~ks range at least as strong as the observed one, was 0.5\%. This is consistent with the chance probability estimated previously from the real data alone.
\end{abstract}


\section{Introduction}

Magnetars are isolated neutron stars whose activity is powered by the dissipation of extremely strong magnetic fields.
They generally have spin periods of a few seconds and large spin-down rates, which altogether imply surface dipole fields of $10^{14}$--$10^{15}$~G \citep{1995MNRAS.275..255T,2008A&ARv..15..225M,2015RPPh...78k6901T,2017ARA&A..55..261K}.
Their persistent X-ray spectra commonly comprise a soft, approximately thermal component, and a hard non-thermal component that can dominate above $\sim 10$~keV, often extending to higher energies \citep{2006ApJ...645..556K,2008A&A...489..245D,2014ApJS..212....6O,2017ApJS..231....8E}.
Because both components can be pulsed at the spin period, X-ray timing provides a direct probe of the emission geometry and magnetic structure.
The nature and origin of the hard component remain under debate: proposed explanations include resonant scattering in a twisted, current-carrying magnetosphere, and radiation from relativistic particle outflows (\cite{2002ApJ...574..332T}; \cite{2005ApJ...634..565T}; \cite{2008ApJ...686.1245R}; Beloborodov \yearcite{2013ApJ...777..114B}, \yearcite{2013ApJ...762...13B}; \cite{2014ApJ...786L...1H}), but no single picture has yet achieved general consensus.

In addition to the spin period, some magnetars show a second, much longer periodicity at a period of $T\gg P$, with which the pulse phase varies periodically.
This behavior, called {\em pulse-phase modulation} (PPM), will reduce the pulse visibility when the full observation is folded using a single spin period, but the pulse coherence can be restored by correcting the photon arrival times for this disturbance via a procedure called {\em demodulation}.

The PPM effect was first recognized by \citet{2014PhRvL.112q1102M} in the bright magnetar 4U~0142+61.
Through a simple epoch-folding analysis of the Suzaku data taken in 2009, its known pulsation was detected at a period of $P=8.6889$ s at energies below 10~keV, but the pulse detection failed above 10 keV.
This contrasted with a preceding Suzaku observation made in 2007 under a very similar condition, in which the pulses were clearly detected both in the soft and hard X-rays \citep{2011PASJ...63..387E}.
Examination of shorter data segments in 2009 suggested that the hard-pulse phase changed slowly during the observation.
Through the demodulation, the hard pulses were recovered, and the modulation period was found at $T \sim 55$~ks, which is $\sim 10^4$ times the spin period.
The effect was reconfirmed in a follow-up Suzaku observation in 2013, and a NuSTAR data set \citep{2019PASJ...71...15M}.

The second example of the PPM was found at $T \sim 36$~ks from 1E~1547.0$-$5408, with Suzaku \citep{2016PASJ...68S..12M}, and then with NuSTAR by \citet{2021MNRAS.502.2266M} (hereafter Max21).
This radio-emitting magnetar has a short spin period of $P \sim 2.07$~s, and has shown repeated high-energy activity (Camilo et al.\ \yearcite{2007ApJ...666L..93C}, \yearcite{2008ApJ...679..681C}; \cite{2008ApJ...676.1178H}; \cite{2010PASJ...62..475E}; \cite{2011A&A...529A..19B}; \cite{2012ApJ...748....3D}; \cite{2012ApJ...748..133K}; \cite{2023ApJ...945..153L}).
The PPM was later observed from the two most active magnetars, SGR~1900+14 \citep{2021ApJ...923...63M} and SGR~1806$-$20 \citep{2024PASJ...76..688M}, as well as from three more magnetars, 1E~1841$-$045, SGR~0501+4516, and 1RXS~J170849.0$-$400910 \citep{2024MNRAS.532.4535M}.
In five of these seven magnetars, the PPM was detected in different observations with consistent modulation periods (\cite{2024MNRAS.532.4535M} and references therein).
The PPM phenomenon, thus detected in the seven magnetars, is likely to be common to the hard component of many, if not all, magnetars.

The reported PPM effects share several properties.
The phase modulation is predominantly associated with the hard X-ray pulsation,
where the pulse arrival times periodically advance and delay by up to $A\sim0.1P$ (i.e., $\sim0.1$ cycle in pulse phase),
whereas the soft-band pulsation remains highly periodic,
with $A/P\lesssim0.02$.
This energy dependence rules out a light-travel-time origin, such as orbital motion in a binary, because such an effect would shift the arrival times of photons of all energies equally.
The ratio of the pulse period to the modulation period, $P/T$, also falls in a relatively narrow range, from $0.6\times10^{-4}$ to $6\times10^{-4}$
(\cite{2024MNRAS.532.4535M} and references therein).
These shared properties suggest a common physical mechanism operating behind the PPM phenomenon.

The PPM phenomenon has so far been interpreted consistently (Makishima et al.\ \yearcite{2014PhRvL.112q1102M}, \yearcite{2016PASJ...68S..12M}, \yearcite{2024MNRAS.532.4535M})
in terms of free precession of neutron stars that are axially deformed by internal toroidal magnetic fields.
When the star is deformed to an ellipticity $\epsilon$ but still retains axial symmetry, the rotation about the stellar symmetry axis and the free precession about the angular-momentum direction have periods that are slightly (by $\sim \epsilon$) different.
Their beat produces a much longer period $T\simeq P/(\epsilon\cos\alpha)$, where $\alpha$ is the angle, called wobbling angle, between the two axes.
The observed $P/T$ ratios therefore indicate $\epsilon\cos\alpha\sim10^{-4}$.
Further assuming $\cos \alpha \sim 1$, the toroidal field then needs to be of order $10^{16}$~G
\citep{2002PhRvD..66h4025C,2004ApJ...600..296I}, which is much stronger than their inferred external dipole fields of $10^{14}$--$10^{15}$~G.

At present, the free-precession scenario has not yet reached a level wherein a particular emission geometry (including the radiation anisotropy) can be uniquely specified.
Nevertheless, we can identify three general conditions that are necessary for free precession to produce the observable PPM: a non-zero deformation ($\epsilon\ne0$), a non-zero wobble angle ($\alpha\ne0$), and a radiation pattern that breaks axial symmetry around the stellar symmetry axis (Makishima et al.\ \yearcite{2021MNRAS.502.2266M}, \yearcite{2024PASJ...76..688M}, \yearcite{2024MNRAS.532.4535M}).
The first two are properties of the star itself, and are therefore common to the soft and hard X-ray components.
The fact that the PPM is seen in the hard component but hardly in the soft component should then be ascribed to the third condition.
That is, the soft X-ray emission must have a radiation pattern that is symmetric about the stellar symmetry axis, whereas the hard X-ray emission must break this symmetry.
Because this general argument can explain the difference between the two components, we adopt the free-precession interpretation as a working hypothesis in the present paper.

These timing studies of magnetars afford valuable estimates of their toroidal magnetic fields, which are otherwise difficult to measure, and will eventually deepen our understanding of the neutron-star interior and exotic physics taking place therein \citep{2016PNAS..113.3944G,2023MNRAS.519.1080G,2023MNRAS.519.3776F}.
However, we do not step into these theoretical aspects, and instead, revisit the statistical significance of the reported PPM examples.
Generally, assessing the significance of PPM is less straightforward than establishing a spin period.
In a spin-period search, we mainly scan the trial period $P$, whereas in a demodulation search, we need to vary also $T$, $A$, and modulation phase, in order to identify the condition that maximizes the pulse visibility.
Because these trials are correlated, their effective number is difficult to determine analytically.
The previous PPM studies addressed this problem with control tests applied to the observed data themselves, through randomization of the pulse phases, or examinations of $T$-ranges in which no celestial PPM signal is expected (Makishima et al.\ \yearcite{2016PASJ...68S..12M}, \yearcite{2019PASJ...71...15M}, \yearcite{2021MNRAS.502.2266M}).

In the present paper, we try to complement those previous assessments with a direct Monte Carlo approach.
That is, we generate a number of mock event data sets, each of which reproduces the observing windows, event counts, the spin period, and the pulse amplitude of the real data, but contains no long-period phase modulation.
Each data set is analyzed with the same demodulation search as applied to the real data.
Then, with the adopted analysis settings held fixed, the false-alarm probability of the PPM candidate found in the real data is given by the fraction of those mock data sets in which statistical fluctuations produce an apparent PPM signal at least as strong as the observed one.
We apply this approach to the 2016 NuSTAR observation of 1E~1547.0$-$5408, and evaluate the significance of its $T\sim 36$~ks modulation signal.

In section 2, we independently reprocess the raw data from the same NuSTAR observation analyzed by Max21.
The data are analyzed in section 3 via the same demodulation procedure as in Max21, but using fully independent software.
After reproducing the $T=36$ ks demodulation peak, and examining its consistency with Max21, some improvements are introduced to the analysis condition.
Section 4 is devoted to the construction of 1000 mock data sets, and their analysis in comparison with that from the real data.
The results are discussed in section 5.

\section{Observation and data reduction}
\label{sec:data}

We reanalyze the 2016 April NuSTAR \citep{2013ApJ...770..103H} observation of 1E~1547.0$-$5408 (OBSID 30101035002) used in Max21.
The observation has an elapsed duration of 151.5~ks.
To obtain an independent reduction, we reprocess the raw data and extract the source events for our timing analysis.

We processed the FPMA and FPMB data using HEASoft 6.32.1 and NuSTARDAS v2.1.2, together with CALDB 20240729, following the standard procedures for good-time-interval and event screening.
No additional screening for bursts or flares was applied.
After screening, the exposures corrected for dead time are 82.42~ks for FPMA and 82.14~ks for FPMB.

We corrected the photon arrival times to the Solar-system barycenter using \texttt{barycorr}, adopting the source position $(\alpha,\delta)=(15^{\rm h}50^{\rm m}54^{\rm s}.18,-54^\circ18'23''.90)$ in the International Celestial Reference System (ICRS) and the Jet Propulsion Laboratory (JPL) DE430 planetary and lunar ephemeris.
The corrected arrival times are expressed in Barycentric Dynamical Time (TDB).

Source events from FPMA and FPMB were extracted from circular regions of radius $60''$ centered on the respective source images and combined for the timing analysis.
No background subtraction was applied, so the selected events include background photons within the source regions.
The combined 3--70~keV event list contains 9,462 photons from FPMA and 9,218 from FPMB, giving 18,680 photons in total.
We estimate that the background events account for about
16\% of the selected events.
These photons span 148.60~ks between the first and last arrival times.
Narrower energy bands used in the timing analysis are selected from this event list.

As a cross-check of the independent reduction, we produced source-region light curves without background subtraction in the 3--10, 10--25, and 25--70~keV bands and compared them with figure~2 of Max21.
The overall behavior is consistent with that shown by Max21.

The light curves from both modules show an increase in count rate in a 500~s interval approximately 42~ks after the observation start, most clearly in the 3--10~keV band.
In this interval,
the 3--10~keV source-region counts rise by factors of 2.5 (FPMA) and 1.6 (FPMB) relative to the preceding 500~s.
Because the increase appears in both modules and only in the source regions,
where the expected background stays at 4 counts or fewer per 500~s,
we attribute it to a brightening of 1E~1547.0$-$5408 itself, and therefore retain this interval in the timing analysis.

\section{Timing analysis and demodulation results}
\label{sec:timing}
\label{sec:method}
\label{sec:energy_selection}

\subsection{Spin period and period derivative}
\label{sec:pdot_harmonics}
\label{sec:pdot_determination}

Using epoch folding with the $Z_m^2$ statistic, we first determined the spin parameters in the 3--10~keV band and then examined the pulsation in several energy bands.
Whereas Max21 assumed the pulse period to be constant throughout the observation, we include the period derivative $\dot P$.
The rotational phase of a photon arriving at time $\tau$ is then calculated with the quadratic phase model as
\begin{equation}
  \phi(\tau) =
  \mathrm{frac}\left[
    \frac{\tau-t_{\rm ref}}{P_0}
    -
    \frac{\dot P}{2P_0^2}(\tau-t_{\rm ref})^2
  \right],
  \label{eq:phase_pdot}
\end{equation}
where $\mathrm{frac}(x)$ denotes the fractional part of $x$, and $P_0$ is the spin period at the reference epoch $t_{\rm ref}$.
We set $t_{\rm ref}$ near the middle of the observation, at 199142161.147~s in NuSTAR mission time after the barycentric correction (TDB; section~\ref{sec:data}).

For a trial period $P$ which is substituted for $P_0$ in equation~(\ref{eq:phase_pdot}), and with $\dot P$ fixed, we evaluate the periodicity significance with the $Z_m^2$ statistic \citep{1983A&A...128..245B}.
It is defined as
\begin{equation}
  \begin{split}
    Z_m^2(P) = \frac{2}{N}\sum_{k=1}^{m}
    \Biggl[ &\left(\sum_{i=1}^{N}\cos 2\pi k\phi_i\right)^2 \\
            &+\left(\sum_{i=1}^{N}\sin 2\pi k\phi_i\right)^2 \Biggr],
  \end{split}
  \label{eq:z2_unbinned}
\end{equation}
where $N$ is the number of photons, $\phi_i$ is the rotational phase of the $i$th photon, and $m$ is the highest Fourier harmonic included in the sum.
For a given number of photons and fixed $m$, a larger $Z_m^2$ means that the photon-number distribution as a function of $\phi_i$ (i.e., the folded pulse profile) is more structured, and hence that the pulsation is more significant.
If the photons are uniformly distributed in pulse phase, i.e., if there is no pulsation at $P$, then $Z_m^2$ follows a $\chi^2$ distribution with $2m$ degrees of freedom and a mean of $2m$ \citep{1983A&A...128..245B}.
If the mean-normalized pulse profile is written as $1+\sum_k\left(a_k\cos2\pi k\phi+b_k\sin2\pi k\phi\right)$, equation~(\ref{eq:z2_unbinned}) gives the expectation value as
\begin{equation}
  \langle Z_m^2\rangle \simeq 2m+\frac{N}{2}\sum_{k=1}^{m}\left(a_k^2+b_k^2\right),
  \label{eq:z2_expect}
\end{equation}
so that $\langle Z_m^2\rangle-2m$ is proportional to the number of photons times the relative pulse amplitude squared.

\begin{figure}[tbp]
  \centering
  \IfFileExists{figure/pdot_maxZ4_vs_pdot.pdf}{%
    \includegraphics[width=\columnwidth]{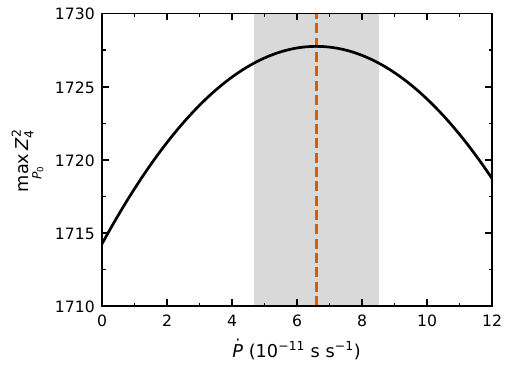}}{%
    \fbox{\parbox{0.9\columnwidth}{\centering Figure pending:\\
    pdot\_maxZ4\_vs\_pdot.pdf}}}
  \caption{\raggedright The maximum $Z_4^2$ over $P_0$, shown as a function of the trial $\dot P$, for the 3--10~keV FPMA+FPMB events.
    At each $\dot P$, $P_0$ is optimized over 2.0867083--2.0867123~s in steps of $0.1\,\mu{\rm s}$.
    The dashed line marks the adopted $\dot P=6.6\times10^{-11}\,{\rm s\,s^{-1}}$, and the shaded band its $1\sigma$ uncertainty.}
  \label{fig:pdot_scan}
\end{figure}

The values of $P_0$ and $\dot P$ were determined in the 3--10~keV band.
The soft-band pulsation is expected to be nearly free of the PPM (see the Introduction), and this band contains 15,216 of the 18,680 events in 3--70~keV.
We calculated $Z_4^2$ on grids of $P_0=2.086\,708\,3$--$2.086\,712\,3$~s in steps of $0.1~\mu$s, and $\dot P=0$--$1.2\times10^{-10}\,{\rm s\,s^{-1}}$ in steps of $1\times10^{-12}\,{\rm s\,s^{-1}}$.
Figure~\ref{fig:pdot_scan} shows the maximum $Z_4^2$ over $P_0$, presented as a function of $\dot P$.
The maximum, $Z_4^2=1727.76$, was attained at
\begin{equation}
  P_0 = 2.086\,710\,3 \pm 0.000\,000\,4~{\rm s}
  \label{eq:P0}
\end{equation}
and $\dot P=(6.6\pm1.9)\times10^{-11}\,{\rm s\,s^{-1}}$, where the $1\sigma$ uncertainties are the standard deviations of the best-fit values in 1000 bootstrap resamplings of the 3--10~keV events.
With $\dot P$ fixed to 0, the maximum is $Z_4^2=1714.26$, so that including $\dot P$ raises it by 13.50.

Because $t_{\rm ref}$ lies near the middle of the observation, this $P_0$ can be compared directly with the value $2.086\,710\pm0.000\,005$~s derived by Max21 assuming $\dot P=0$.
The two period measurements differ by $0.3~\mu$s, which is well within the mutual uncertainty.
We take this $P_0$ as the fiducial pulse period of the present observation.
In the following analysis, $\dot P$ is fixed at $6.6\times10^{-11}\,{\rm s\,s^{-1}}$, whereas $P_0$ is searched over a narrow range around equation~(\ref{eq:P0}).

\begin{figure}[tbp]
  \centering
  \includegraphics[width=\columnwidth]
  {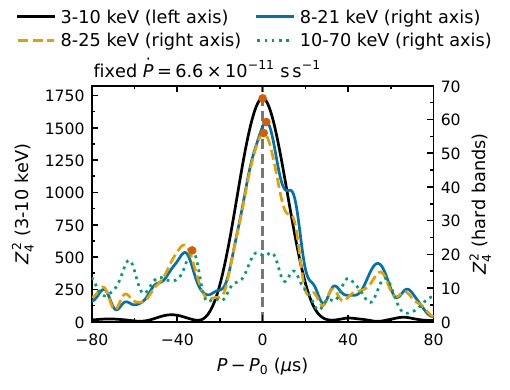}
  \caption{\raggedright $Z_4^2$ periodograms of the FPMA+FPMB events in four energy bands, obtained by epoch folding with $\dot P=6.6\times10^{-11}\,{\rm s\,s^{-1}}$.
    The trial period is sampled over $\pm80\,\mu{\rm s}$ around $P_0=2.0867103(4)$~s in steps of $0.10\,\mu{\rm s}$.
    The vertical dashed line marks $P_0$, and the filled circles mark the maximum of each curve.
    The 3--10~keV curve refers to the left vertical axis, and the other curves to the right vertical axis.}
  \label{fig:periodogram}
\end{figure}

Figure~\ref{fig:periodogram} shows $Z_4^2(P)$ periodograms in the 3--10, 8--21, 8--25, and 10--70~keV bands, which contain 15,216, 2693, 3008, and 3464 photons, respectively.
They were calculated via the standard epoch-folding analysis with $m=4$ as in Max21, and with $\dot P$ fixed at the value determined above.
The 3--10~keV periodogram shows a strong peak at $P_0$, with $Z_4^2=1727.76$, which is the maximum found in the ($P_0$, $\dot P$) grid search above.

The pulsation is much weaker in the harder bands.
The 8--21 and 8--25~keV periodograms also show peaks within $2\,\mu{\rm s}$ of $P_0$, but with lower values of $Z_4^2\simeq59$ and $56$, respectively.
The 10--70~keV periodogram shows no clear peak in the searched period range; its largest value is only $Z_4^2=21.16$.
This could be due either to the smaller photon numbers than in 3--10~keV, or to a decrease in the pulse fraction (equation~\ref{eq:z2_expect}).
We therefore estimated the pulse fraction as ${\rm PF}=(F_{\rm max}-F_{\rm min})/(F_{\rm max}+F_{\rm min})$, where $F_{\rm max}$ and $F_{\rm min}$ are the count rates in the highest and lowest of the 32 phase bins of the background-inclusive folded profile.
The pulse fraction is $(48.4\pm2.8)\%$ in 3--10~keV and $(29.9\pm7.2)\%$ in 8--21~keV, with $1\sigma$ Poissonian uncertainties; noise in the selected extreme bins biases these values upward, especially in 8--21~keV.
In 10--70~keV, the pulse fraction at $P_0$ is below 11.5\% (90\% confidence), assuming a sinusoidal pulse.

The lower background-inclusive pulse fraction in the harder bands reconfirms the implication of figure~5 of Max21, that the pulse fraction rapidly decreases when photons above $\sim 10$~keV are included.
Max21 also regarded this behavior as evidence of the PPM, which would smear the folded pulse profile.
Therefore, we next try to recover the hard X-ray pulsations through the demodulation analysis.

\subsection{Demodulation search}
\label{sec:demod_method}
In the 10--70~keV band, the epoch-folding analysis
failed to detect the pulsation,
most likely due to the PPM disturbance as reported by Max21.
To search the hard-band pulsation for the expected PPM,
we conduct the demodulation analysis.
That is, we correct each photon arrival time $t$
for a sinusoidal delay as
\begin{equation}
  t' = t - A\sin\!\left[
    2\pi\frac{t-t_{\rm ref}}{T}+\psi
  \right],
  \label{eq:demod}
\end{equation}
where $T$ is the modulation period, $A$ is the
amplitude of the arrival-time modulation,
and $\psi$ is its phase at $t_{\rm ref}$.
The rotational phase is then calculated by
substituting $\tau=t'$ into equation~(\ref{eq:phase_pdot});
the uncorrected case corresponds to $A=0$, or $\tau=t$.

We perform the demodulation search in the 8--21~keV band, based on the following considerations.
Equation~(\ref{eq:demod}) applies the same correction
to all photons in the analyzed energy band.
Because Max21 found that the modulation amplitude and phase
depend on energy in a complex way (figure~11a of Max21),
a single sinusoidal correction may be less effective
for a very broad energy band;
we therefore use a band of moderate width.
Among the hard X-ray bands (figure~\ref{fig:periodogram}),
the highest $Z_4^2$ is obtained in 8--21~keV,
even though it contains somewhat fewer photons (2693)
than the 8--25~keV range (3008 photons) used by Max21.
This selection is also supported by figure~11 of Max21,
where the PPM parameters are observed to change significantly
across the 20--30~keV interval.

In the demodulation search,
we calculate $Z_m^2$ from a histogram of
the photon distribution across the pulse phase,
with $N_\phi=360$ equal bins,
rather than from the pulse phases of individual photons.
This makes the calculation much faster.
Although the binning reduces the power of the $k$th harmonic
($k$ being a positive integer)
of the pulse profile by a factor
$[\sin(\pi k/N_\phi)/(\pi k/N_\phi)]^2$,
this effect is less than 0.2\% for $k\leq8$.

At each trial $T$, we maximize $Z_m^2$
by scanning $A$, $\psi$, and $P_0$,
while keeping $\dot P$ fixed.
The trial values are $T=10$--100~ks in steps of 0.1~ks,
$A=0$--1.0~s in steps of 0.01~s,
$\psi=0^\circ$--$350^\circ$ in steps of $10^\circ$,
and $P_0=2.086\,705$--$2.086\,715$~s in steps of $2~\mu$s.
The improvement in the pulse significance
due to the demodulation is evaluated
by the increase in $Z_m^2$ as
\begin{equation}
  \Delta Z^2_m(T)=
  \max_{A,\psi,P_0} Z_m^2(T,A,\psi,P_0)
  -
  \max_{P_0} Z_m^2(A=0,P_0),
  \label{eq:delta_z_main}
\end{equation}
where the second term on the right side
is the maximum without demodulation,
obtained when $P_0$ is allowed to vary in the same way,
but $A=0$ is fixed.

To choose the optimum harmonic cutoff $m$,
we use the criterion of the H-test \citep{1989A&A...221..180D}.
That is, in a search for a periodicity with an unknown pulse shape,
it dictates that the optimum $m$ should maximize the quantity
\begin{equation}
  C_m=Z^2_{m,\rm peak}-4(m-1),
  \label{eq:c_m}
\end{equation}
where $Z^2_{m,\rm peak}$ is the maximum of $Z_m^2$
over all trial values of $T$, $A$, $\psi$, and $P_0$.
If the intrinsic pulse profile has an insignificant ($m+1$)-th harmonic,
we expect $Z^2_{m+1} \sim Z^2_{m}+2$ on average for fixed $T$, $A$, $\psi$, and $P_0$ (equation~\ref{eq:z2_expect}),
where the increment by 2 is due to the noise contribution.
The penalty term $4(m-1)$ is twice this noise contribution per harmonic, so that
a larger $m$ is preferred only if each additional harmonic
raises $Z^2_{m,\rm peak}$ by more than 4 on average.
The value of $m$ selected by this criterion depends
on the pulse profile being analyzed,
as well as on the photon statistics.

When the data have no intrinsic periodicity,
$Z_m^2$ for a single trial follows
a $\chi^2$ distribution with $2m$ degrees of freedom.
However, this distribution cannot be used
to evaluate the significance of $\Delta Z^2_m(T)$,
for the following two reasons.
One is that our null hypothesis is
that the pulsation suffers no PPM,
rather than that there is no pulsation.
The other is that the peak is identified through many
trials in $T$, $A$, $\psi$, and $P_0$ (the so-called look-elsewhere effect).
These trials, particularly adjacent values of $T$,
are strongly correlated,
so the effective number of independent trials cannot be derived
from the grid size \citep{2010EPJC...70..525G}.
We therefore estimate the false-alarm probability at fixed $m$
through a Monte Carlo technique;
the choice of $m$ itself is not included.

\subsection{The 36~ks modulation}
\label{sec:demod_result}

\begin{figure}[!htb]
  \centering
  \includegraphics[width=\columnwidth]{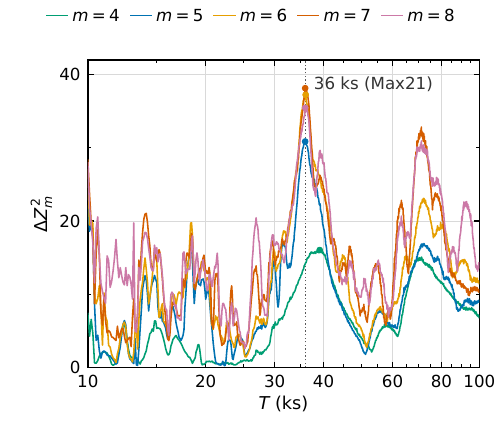}
  \caption{\raggedright $\Delta Z^2_m$ (equation~\ref{eq:delta_z_main}) as a function of the trial modulation period $T$ for $m=4$--8, calculated from the 8--21~keV FPMA+FPMB events.
    At each $T$, $Z_m^2$ is maximized over $A$, $\psi$, and $P_0$ with $\dot P$ fixed.
    The filled circles mark the maximum of each curve (table~\ref{tab:m_dependence}), and the vertical dotted line indicates $T=36$~ks, the modulation period reported by Max21.}
  \label{fig:dz_T}
\end{figure}

Figure~\ref{fig:dz_T} shows $\Delta Z^2_m$ as a function of $T$ for $m=4$--8,
calculated from the 8--21~keV FPMA+FPMB events,
and table~\ref{tab:m_dependence} lists the results
of the same search for $m=1$--8.
For every $m$, the maximum $\Delta Z^2_m$ is found at $T=35.0$--39.1~ks.
We hence consider that our analysis has
arrived at the same 36 ks PPM as found by Max21,
putting aside its significance.
In particular, the phase $\psi$ at the maximum depends little on $m$,
staying within $200^\circ$--$240^\circ$ (the absolute value of $\psi$ has no physical meaning, because it depends on the choice of $t_{\rm ref}$).
The same observation applies to the modulation amplitude $A$.
These mean that the data can specify
the PPM behavior (e.g., in terms of free precession)
regardless of the choice of $m$ in the data analysis.

The value of $\Delta Z^2_m$ at the maximum, and hence the PPM significance, depends considerably on $m$, however.
It is much larger for $m\geq5$ than for $m\leq4$.
Among $m=1$--8, $C_m$ (equation~\ref{eq:c_m}) is
largest at $m=7$ (table~\ref{tab:m_dependence}),
and we therefore adopt $m=7$ in the following.
Then, the maximum of $\Delta Z^2_7(T)$
over the full 10--100~ks range,
$\Delta Z^2_{7,\rm obs}=38.12$,
is found at $T_\ast=35.9$~ks,
with $A_\ast=0.15$~s,
$\psi_\ast=200^\circ$,
and $P_\ast=2.086713$~s,
which we refer to as the best-fit parameters.
This $A_\ast$
corresponds to $A_\ast/P_\ast\simeq0.072$
in spin cycles,
or $\simeq26^\circ$ in spin phase.
Even when we select $m=5$, 6, or 8 instead,
the best-fit parameters remain nearly the same.
When the same $m=7$ search is applied to the 8--25~keV band used by Max21, the maximum is again found at $T=35.9$~ks, with $\Delta Z^2_7=28.41$.

\begin{table}[t]
  \tbl{Demodulation results for each harmonic cutoff $m$.\footnotemark[$*$]}{%
  \scriptsize\setlength{\tabcolsep}{3pt}%
  \begin{tabular}{rccccccc}
    \hline
    $m$ & $Z^2_{m,A=0}$ & $Z^2_{m,\rm peak}$ & $\Delta Z^2_m$ & $C_m$\footnotemark[$\dagger$] & $T$ (ks) & $A$ (s) & $\psi$ \\
    \hline
    1 & 51.76 & 61.16 & 9.40 & 61.16 & 35.0 & 0.21 & $240^\circ$ \\
    2 & 52.18 & 64.54 & 12.36 & 60.54 & 35.2 & 0.23 & $230^\circ$ \\
    3 & 55.19 & 71.55 & 16.36 & 63.55 & 36.9 & 0.18 & $220^\circ$ \\
    4 & 58.81 & 74.85 & 16.04 & 62.85 & 39.1 & 0.16 & $220^\circ$ \\
    5 & 60.29 & 91.14 & 30.85 & 75.14 & 35.9 & 0.15 & $200^\circ$ \\
    6 & 60.65 & 97.88 & 37.23 & 77.88 & 36.0 & 0.15 & $210^\circ$ \\
    7 & 64.32 & 102.44 & 38.12 & 78.44 & 35.9 & 0.15 & $200^\circ$ \\
    8 & 67.01 & 102.45 & 35.44 & 74.45 & 35.9 & 0.15 & $200^\circ$ \\
    \hline
  \end{tabular}}\label{tab:m_dependence}
  \begin{tabnote}
    \footnotemark[$*$] 8--21~keV FPMA+FPMB events. $T$, $A$, and $\psi$ are the values at the maximum of $\Delta Z^2_m$ over 10--100~ks, obtained on the grid of subsection~\ref{sec:demod_method}; no confidence intervals are assigned. \\
    \footnotemark[$\dagger$] $C_m=Z^2_{m,\rm peak}-4(m-1)$, the criterion of equation~(\ref{eq:c_m}).
  \end{tabnote}
\end{table}

Although the present analysis and Max21 use the same observation and the same sinusoidal correction,
the results somewhat differ in details.
While Max21 found an optimum PPM signal
using the 8--25 keV band and $m=4$,
we prefer the 8--21 keV range and $m=7$.
These differences are thought to arise mainly
because we correctly included $\dot P$,
whereas Max21 assumed $\dot P=0$.
When $\dot P$ is properly considered,
the pulse profile can be recovered to finer details,
so that a higher $m$ is favored.
However, this advantage of incorporating the correct $\dot P$
would be canceled if the upper energy were
raised from 21 keV to 25 keV,
because the energy dependence of $A$ and $\psi$ (Max21)
then starts working more strongly,
causing a pulse degradation.
As a confirmation of the above guess,
we went back to the photon list
and analysis software of Max21,
and included $\dot P$ as we selected.
Then, nearly the same results as
figure~\ref{fig:dz_T} were derived.
Thus, the two studies are considered consistent.

\label{sec:excision}
The 8--21~keV results above include the 500~s brightening of the source (section~\ref{sec:data}).
To examine its influence, we repeated the same scan after removing this interval, which leaves 2624 events.
The best-fit parameters remain unchanged, and $\Delta Z^2_7$ decreases from 38.12 to 35.42, i.e., by about 7\%.

As a soft-band comparison, we applied the same $m=7$ scan to the 3--10~keV FPMA+FPMB events, using the same $P_0$ grid and fixed $\dot P$ as for the 8--21~keV band.
At $T=35.9$~ks, the best correction has $A=0.02$~s and $\Delta Z^2_7=2.77$, compared with $A_\ast=0.15$~s and $\Delta Z^2_7=38.12$ in 8--21~keV.
In the 3--10~keV band, the maximum over 10--100~ks is $\Delta Z^2_7=12.52$ (at $T=91.1$~ks).
If the 3--10~keV pulse were modulated in the same way as the 8--21~keV pulse, the modulation would appear much more clearly in the soft band, because its pulsation is much stronger (subsection~\ref{sec:pdot_harmonics}).
Applying the best-fit 8--21~keV correction to the 3--10~keV events, however, lowers $Z_7^2$ at $P_\ast$ from 1676.85 to 1479.37, rather than raising it.
The 3--10~keV pulse therefore does not follow the modulation found in 8--21~keV.

\begin{figure}[tbp]
  {\centering
  \includegraphics[width=\columnwidth,height=0.48\textheight,keepaspectratio]{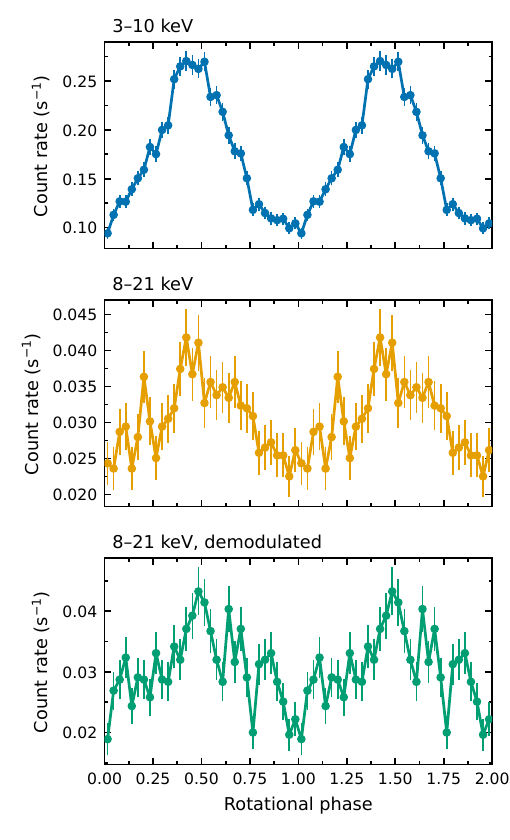}
  \par}
  \caption{\raggedright Folded pulse profiles of 1E~1547.0$-$5408.
    Top: 3--10~keV, folded with the spin parameters ($P_0$ and $\dot P$) and without demodulation.
    Middle: 8--21~keV, folded in the same way.
    Bottom: 8--21~keV after the best-fit demodulation correction ($T=35.9$~ks, $A=0.15$~s, $\psi=200^\circ$, and $P=2.086713$~s).
    Each profile has 32 phase bins per cycle and is shown over two cycles without smoothing; the error bars are Poisson errors.
    All profiles include $\dot P=6.6\times10^{-11}\,{\rm s\,s^{-1}}$ and are folded with $t_{\rm ref}=199142161.147$~s (NuSTAR mission time, TDB), at which $\psi$ is defined.}
  \label{fig:real_pulse_profiles}
\end{figure}

Figure~\ref{fig:real_pulse_profiles} shows the folded pulse profiles.
The 3--10~keV pulse is broad and single-peaked.
The undemodulated 8--21~keV profile (middle panel) peaks at a similar phase, but has a lower pulse fraction (subsection~\ref{sec:pdot_harmonics}) and larger relative errors, because it contains fewer photons.
The bottom panel shows the same events after the best-fit demodulation.
Consistent with the increase of $Z_7^2$ from 64.32 to 102.44, the corrected profile shows more pronounced fine structure.

\section{Monte Carlo simulations and statistical significance}
\label{sec:mock_calibration}

To evaluate the false-alarm probability of the 36~ks modulation for the fixed analysis settings, we generate mock event lists that contain the rotational pulsation of 1E~1547.0$-$5408 but no PPM.
As the null model, we adopt a stationary pulse profile that reproduces the observed raw 8--21~keV profile using its lowest Fourier harmonics.
Each mock list is analyzed with the same demodulation search as the real data (subsection~\ref{sec:demod_method}).
The false-alarm probability is then given by the fraction of the mock lists in which the maximum of $\Delta Z^2_7$ over $T=10$--100~ks is at least as large as the observed one.

\subsection{Null model and mock generation}
\label{sec:mock_generation}

Each mock event list contains exactly $N_{\rm obs}=2693$ events, the number of 8--21~keV events in the real data.
Their arrival times $t$ are drawn from a probability distribution, which is defined as
\begin{equation}
  p(t\mid N_{\rm obs}) \propto W_{\rm GTI}(t)\,S\bigl[\phi(t)\bigr].
  \label{eq:mock_time_density}
\end{equation}
Here, $W_{\rm GTI}(t)$ is a window function which is unity within the 455 merged FPMA+FPMB GTIs (both modules observe simultaneously during 99.5\% of this time) and zero otherwise;
$\phi(t)$ is the pulse phase given by
equation~(\ref{eq:phase_pdot}) with $\tau=t$, $P_0=2.0867103$~s,
and $\dot P=6.6\times10^{-11}\,{\rm s\,s^{-1}}$;
$S(\phi)$ ($0 \le \phi <1$)
is a positive stationary pulse profile
whose average over the rotational phase is unity (equation~\ref{eq:template}).
The mock data thus reproduce the photon number,
the observing windows, the spin period,
and the pulse profile of the real data,
but contain no long-period phase modulation.

\begin{figure}[t!]
  \centering
  \includegraphics[width=\columnwidth]{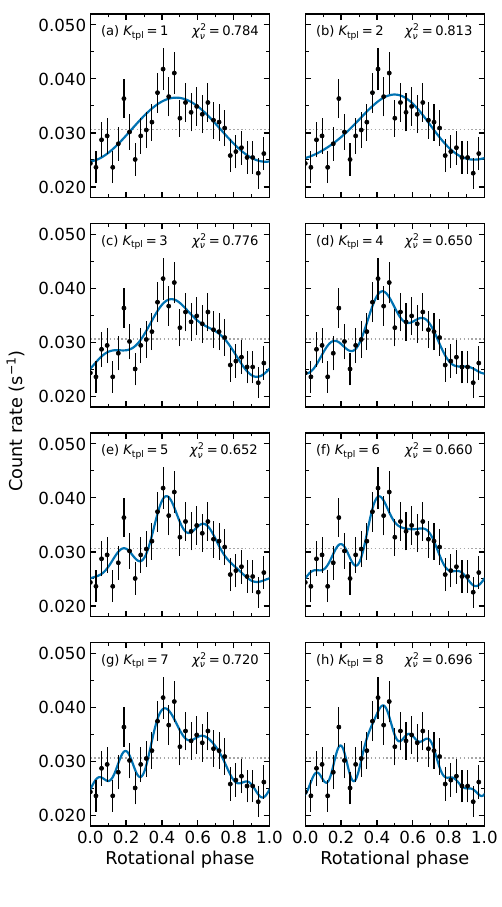}
  \caption{\raggedright Fourier fits to the undemodulated 8--21~keV pulse profile, containing harmonics through $K_{\rm tpl}=1,\ldots,8$.
    Points show the 32-bin count rates with Poisson errors, and the dotted line marks the mean.
    The reduced $\chi^2$ of each fit, $\chi^2_\nu$, is given in each panel.}
  \label{fig:pulse_template_profiles}
\end{figure}

\begin{figure*}[tbp]
  {\centering  \includegraphics[width=0.90\textwidth,height=0.48\textheight,keepaspectratio]{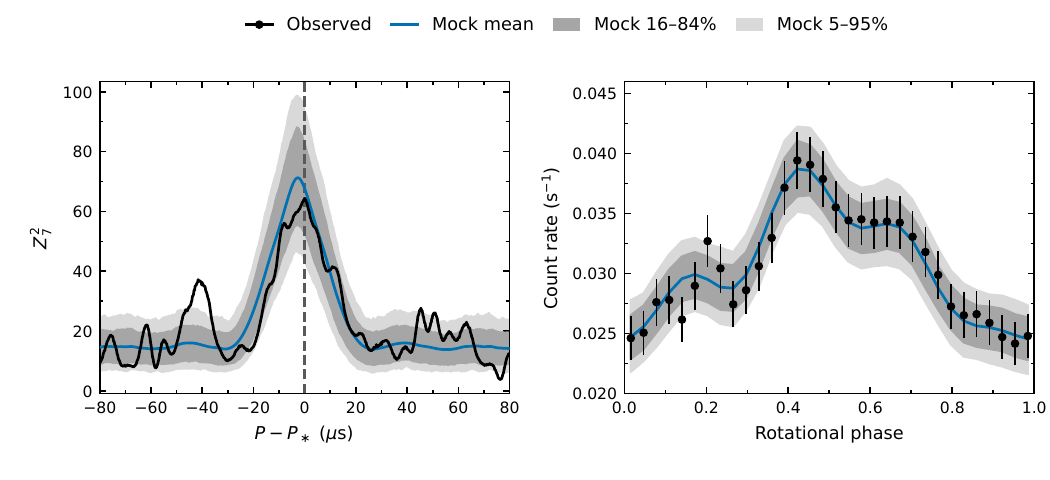}
  \par}
  \caption{\raggedright Diagnostics for the $K_{\rm tpl}=4$ null model in the 8--21~keV analysis.
    Left: the binned $Z_7^2(P)$ periodogram without demodulation, for the observed events and the 1000 mock lists, shown relative to $P_\ast=2.086713$~s.
    Right: the observed undemodulated rotational profile (count rate per phase bin) compared with the mean and the central 68\% and 90\% envelopes of the same mock lists.
    The observed and mock profiles are both smoothed by averaging each phase bin with its two neighbors, with weights of 1/4, 1/2, and 1/4; the error bars of the observed profile are the Poisson errors propagated through this averaging.}
  \label{fig:mock_validation}
\end{figure*}

To describe the stationary pulse profile
in the mock data,
we construct a template profile,
in terms of Fourier series which consists of harmonics from the fundamental
to a positive integer $K_{\rm tpl}$, given as
\begin{equation}
  S(\phi)=1+\sum_{k=1}^{K_{\rm tpl}}
  \left(a_k\cos2\pi k\phi+b_k\sin2\pi k\phi\right).
  \label{eq:template}
\end{equation}
Thus, $K_{\rm tpl}$ specifies the harmonics in the pulse template,
whereas $m$ specifies those included in the
evaluation of the pulse detection significance.
We obtain $a_k$ and $b_k$ by Fourier-transforming the 32-bin raw ($A=0$) pulse profile measured in the 8--21~keV range.
Figure~\ref{fig:pulse_template_profiles}
compares the observed profile (black points)
with the templates (blue curves) generated by equation~(\ref{eq:template})
using different values of $K_{\rm tpl}$.
There, the reduced $\chi^2$ of each template
fitted to the 32-bin profile is also given.
As $K_{\rm tpl}$ gets larger,
the template becomes able to reproduce
finer structures of the observed profile, but
all fits with $K_{\rm tpl}=1$--$8$ are acceptable
with $\chi^2_\nu=0.65$--0.81, so that the fits alone do not single out one template.
The $K_{\rm tpl}=4$ template gives the smallest $\chi^2_\nu$, and extends to the fourth harmonic, which has the largest power among the higher harmonics (appendix~\ref{app:profile_power}).
We hence adopt $K_{\rm tpl}=4$ as the fiducial null model,
and examine how this selection affects the result.
For each pulse template, we generate 1000 mock event lists by distributing the $N_{\rm obs}$ photons randomly in the GTIs according to equation~(\ref{eq:mock_time_density}).
Figure~\ref{fig:mock_validation} shows that the $K_{\rm tpl}=4$ mocks reproduce the height and width of the main peak in the undemodulated $Z_7^2(P)$ periodogram, as well as the observed undemodulated profile.

\subsection{Mock scans and significance of the 36~ks modulation}
\label{sec:mock_validation}
\label{sec:significance}

For each mock list, we record the maximum of $\Delta Z^2_7$ over 10--100~ks; the parameters at these maxima are examined in appendix~\ref{app:noise_peak}.
If $k$ of the $N_{\rm mock}=1000$ mock lists give a maximum greater than or equal to the observed value, we quote the Monte Carlo false-alarm probability as
\begin{equation}
  p_{\rm MC}=\frac{k}{N_{\rm mock}}.
  \label{eq:pmc}
\end{equation}

\begin{figure}[!t]
  \centering
  \includegraphics[width=\columnwidth]{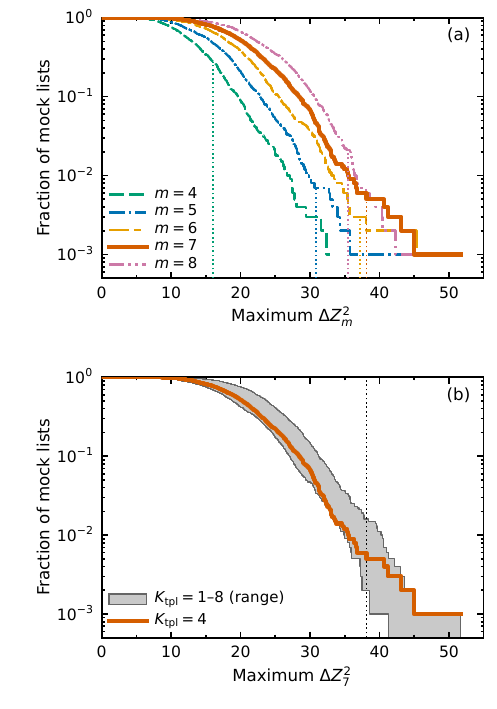}
  \caption{\raggedright Cumulative distribution of the maximum $\Delta Z^2_m$ over $T=10$--$100$~ks for the mock lists, i.e., the fraction of the 1000 lists whose maximum reaches or exceeds each value.
    (a) $K_{\rm tpl}=4$, for $m=4$--$8$.
    (b) $m=7$; the gray band shows the range covered by the curves for $K_{\rm tpl}=1$--$8$.
    The thick solid curve, the same in both panels, is the adopted case ($K_{\rm tpl}=4$, $m=7$).
    The vertical dotted lines mark the observed values, $\Delta Z^2_{m,\rm obs}$ in (a) and $\Delta Z^2_{7,\rm obs}=38.12$ in (b); the height at which a line meets its curve gives $p_{\rm MC}$.}
  \label{fig:Ktpl3_survival}
\end{figure}

Figure~\ref{fig:Ktpl3_survival} shows the distributions of the maximum $\Delta Z^2_m$ in the mock lists as cumulative distribution, i.e., the fraction of the 1000 lists whose maximum reaches or exceeds a given value.
Panel (a) shows the $K_{\rm tpl}=4$ mocks for $m=4$--8, and panel (b) the results at $m=7$ for $K_{\rm tpl}=1$--$8$.
For the adopted $K_{\rm tpl}=4$ and $m=7$, five of the 1000 lists reach or exceed the observed $\Delta Z^2_{7,\rm obs}=38.12$, giving $p_{\rm MC}=0.5\%$; table~\ref{tab:mock_calibration} lists this and the values for the other $m$.
For comparison with this directly counted probability, we describe the tail of this distribution at large $\Delta Z^2_7$ with an exponential function,
\begin{equation}
  {\cal S}_{\rm exp}(z)=C\exp(-\lambda z),
  \label{eq:survival_exponential}
\end{equation}
where $z$ is the maximum $\Delta Z^2_7$ over the search.
We fit $\lambda$ by maximum likelihood to the largest 10\% of the mock maxima, i.e., those above $u=28.39$, and fix $C$ so that ${\cal S}_{\rm exp}(u)=0.1$.
This function gives $5.4\times10^{-3}$ at the observed value (95\% range $2.5$--$9.6\times10^{-3}$ from bootstrap resampling), consistent with the counted value.

\begin{table}[tbp]
  \tbl{False-alarm probabilities from the $K_{\rm tpl}=4$ mocks.\footnotemark[$*$]}{%
  \scriptsize\setlength{\tabcolsep}{4pt}%
  \begin{tabular}{lcrcc}
    \hline
    Statistic & Observed & $k$\footnotemark[$\dagger$] & $p_{\rm MC}$ & 95\% interval\footnotemark[$\ddagger$] \\
    \hline
    $\Delta Z^2_7$ & 38.12 & 5 & 0.005 & 0.0016--0.012 \\
    \hline
    $\Delta Z^2_4$ & 16.04 & 278 & 0.278 & 0.25--0.31 \\
    $\Delta Z^2_5$ & 30.85 & 7 & 0.007 & 0.0028--0.014 \\
    $\Delta Z^2_6$ & 37.23 & 3 & 0.003 & 0.00062--0.0087 \\
    $\Delta Z^2_8$ & 35.44 & 21 & 0.021 & 0.013--0.032 \\
    \hline
  \end{tabular}}\label{tab:mock_calibration}
  \begin{tabnote}
    \footnotemark[$*$] 1000 mock lists generated with the $K_{\rm tpl}=4$ template; all maxima are taken over 10--100~ks. The lower rows give the values for other fixed $m$ (figure~\ref{fig:Ktpl3_survival}a). \\
    \footnotemark[$\dagger$] Number of lists that reach or exceed the observed statistic; $p_{\rm MC}=k/1000$ (equation~\ref{eq:pmc}). \\
    \footnotemark[$\ddagger$] Two-sided 95\% Clopper--Pearson interval.
  \end{tabnote}
\end{table}

\subsection{Dependence on the mock pulse shape}
\label{sec:template_null_sensitivity}

Figure~\ref{fig:Ktpl3_survival}b compares the cumulative distribution at $m=7$ for $K_{\rm tpl}=1$--$8$.
The observed $\Delta Z^2_7$ is reached or exceeded by 16, 10, 10, 5, 4, 2, 8, and 4 of the 1000 mock lists for $K_{\rm tpl}=1$--$8$, respectively, so that $p_{\rm MC}$ ranges from 0.2\% to 1.6\%.
The noise maxima tend to decrease as harmonics are added to the template: the median of the maximum $\Delta Z^2_7$ is 23.8, 23.5, 22.3, 20.3, 19.8, 19.1, 19.7, and 18.9 for $K_{\rm tpl}=1$--$8$, respectively.
This is expected, because a demodulation correction smears the finer structure of a template with more harmonics, which partly offsets the increase of $Z^2_7$ due to noise.
The adopted $K_{\rm tpl}=4$ template gives 0.5\%, whereas the sinusoidal template ($K_{\rm tpl}=1$) gives the largest value, 1.6\%.

\section{Discussion}
\label{sec:discussion}

Using an independently reduced event list and independent timing software, we have reproduced the $\sim36$~ks PPM of the hard X-ray pulse of 1E~1547.0$-$5408 reported by Max21, in both the 8--21~keV band and the 8--25~keV band used by Max21.
The same modulation period was found earlier with Suzaku \citep{2016PASJ...68S..12M}.
We then evaluated its false-alarm probability with 1000 mock event lists that reproduce the pulsation, photon number, and observing windows of the data but contain no PPM.
The probability that a modulation at least as strong as the observed one appears at any $T$ between 10 and 100~ks is 0.5\% with the fiducial pulse template, and 0.2\%--1.6\% with the other templates.
This is consistent with the chance probability of $\sim0.5\%$ that Max21 estimated for the same signal (appendix~D of Max21).
As in previous PPM studies, the soft-band (3--10~keV) pulse shows no sign of the modulation, and excluding the 500~s brightening leaves the best-fit parameters unchanged (subsection~\ref{sec:excision}).

The two estimates were obtained in different ways.
In the previous PPM studies, the chance probability was derived from control tests applied to the observed data themselves (section~1); Max21, for example, examined a range of $T$ in which no PPM is expected, and derived the probability per independent Fourier frequency.
In the present approach, in contrast, the null hypothesis is stated explicitly, as a stationary pulsation without PPM observed through the actual observing windows, and its consequences are obtained by applying to the mock lists exactly the same search as to the real data.
The maximization over $T$, $A$, $\psi$, and $P_0$ within the searched range is therefore included directly, without estimating the effective number of trials, at the cost of assuming a pulse profile for the null model.
The two approaches thus rest on different assumptions and complement each other.
For the present observation, the two approaches, applied with independent data reduction and software, give consistent results.

The mock analysis also clarifies how the significance depends on the harmonic content of the pulse.
A phase modulation of a given amplitude shifts the phase of the $k$th harmonic $k$ times as much as that of the fundamental, so that its effects, and those of the demodulation, are stronger in the higher harmonics.
In the present data, the modulation parameters hardly depend on the harmonic cutoff $m$, but most of the demodulation gain appears only when the fifth and sixth harmonics are included (table~\ref{tab:m_dependence}).
Accordingly, the false-alarm probability at fixed $m$ is 0.3\%--2.1\% for $m=5$--8, whereas it is 28\% for $m=4$ (table~\ref{tab:mock_calibration}).
The choice among $m=5$--8 thus does not change the conclusion above, although these probabilities do not include the selection of $m$ from the same data.

For the same reason, the false-alarm probability depends on the pulse profile assumed for the null model: a demodulation correction smears the finer structure of a template with more harmonics, and lowers the noise maxima (subsection~\ref{sec:template_null_sensitivity}).
The probability thus tends to decrease with $K_{\rm tpl}$, from 1.6\% for the sinusoid ($K_{\rm tpl}=1$) to 0.2\%--0.8\% for $K_{\rm tpl}=5$--$8$.
The undemodulated profile alone does not fix $K_{\rm tpl}$, because its higher harmonics are not individually significant and all the templates fit it acceptably (subsection~\ref{sec:mock_generation}).
This dependence is the main systematic uncertainty of the null model, and is specific to the mock approach, in which the pulse profile must be assumed.
Even the sinusoid, which gives the most conservative value, yields 1.6\%, so that the conclusion above does not change with the choice of the template.

\section{Conclusions}
\label{sec:conclusions}

We independently reduced the NuSTAR observation OBSID 30101035002 of 1E~1547.0$-$5408 and analyzed the data using independent timing software. From the 3--10~keV pulsation, we obtained $P_0=2.086\,710\,3\pm0.000\,000\,4$~s and $\dot P=(6.6\pm1.9)\times10^{-11}\,{\rm s\,s^{-1}}$. We successfully reproduced the hard-band modulation reported by Max21, finding a maximum at $T_\ast=35.9$~ks in both the 8--21~keV band and the 8--25~keV band used by Max21. In the 8--21~keV band, the maximum was obtained with $m=7$, $A_\ast=0.15$~s, and $\Delta Z^2_7=38.12$. Furthermore, the maximum consistently appeared at 35--39~ks for all harmonic cutoffs $m=1$--8 in the 8--21~keV band.

To assess the statistical significance of this modulation, we developed a mock-event framework that reproduces the rotational pulsation without introducing pulse-phase modulation (PPM), allowing us to evaluate the distribution of the maximized demodulation statistic under the same trial structure as the real-data search. In the 10--100~ks search, 5 out of 1000 mock event lists reached or exceeded the observed $\Delta Z^2_7$, corresponding to a false-alarm probability of 0.5\% for the adopted $K_{\rm tpl}=4$ and $m=7$. For $m=5$--8, the false-alarm probabilities ranged from 0.3\% ($m=6$) to 2.1\% ($m=8$). Across the tested null pulse shapes, the false-alarm probability for $m=7$ ranged from 0.2\% to 1.6\%, with 0.5\% for the fiducial template. We also found that the 500~s source brightening contributes to the 36~ks maximum but does not generate it on its own. In contrast to the hard-band pulsation, the 3--10~keV pulse does not follow the 8--21~keV modulation, with the best correction at $T=35.9$~ks yielding only $A=0.02$~s ($A/P\simeq0.01$). The false-alarm probability obtained here is consistent with the chance probability estimated previously by Max21, although it is conditional on the adopted energy band, harmonic cutoff, event selection, spin parameters, and stationary null model.

\begin{ack}
This research has made use of data from the NuSTAR mission, a project led by the California Institute of Technology, managed by the Jet Propulsion Laboratory, and funded by the National Aeronautics and Space Administration, and of the NuSTAR Data Analysis Software (NuSTARDAS), jointly developed by the ASI Space Science Data Center (SSDC, Italy) and the California Institute of Technology (USA).
This research has also made use of data and software provided by the High Energy Astrophysics Science Archive Research Center (HEASARC), which is a service of the Astrophysics Science Division at NASA/GSFC.
\end{ack}

\section*{Funding}

This work is supported by JSPS KAKENHI grant Nos. JP24H02245, JP24K00668, JP24K07021, and JP25K01035.

\section*{Data Availability}

The NuSTAR data analyzed in this work are publicly available from the HEASARC archive under OBSID 30101035002.
The analysis files will be deposited in Zenodo and will include the region files, event table, analysis configuration, mock summary tables, and plotting scripts.

\appendix

\section{Fourier power spectrum of the undemodulated pulse profile}
\label{app:profile_power}

\begin{figure}[tbp]
  \centering
  \includegraphics[width=\columnwidth]{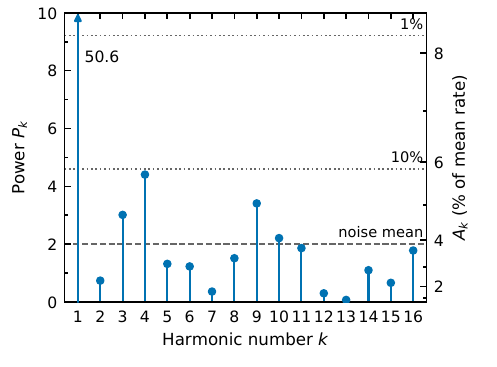}
  \caption{\raggedright Discrete Fourier power spectrum of the undemodulated 8--21~keV pulse profile with 32 phase bins (equation~\ref{eq:profile_power}).
    The dashed line is the mean power expected from Poisson noise, and the dotted lines are the powers that noise alone exceeds with probabilities of 10\% and 1\%.
    The right axis gives the corresponding amplitude relative to the mean count rate, including the background.
    The fundamental ($P_1=50.6$) is off scale.}
  \label{fig:profile_power}
\end{figure}

This appendix examines which harmonics of the undemodulated pulse profile are significant, as a guide to the number of harmonics, $K_{\rm tpl}$, to be included in the pulse template (subsection~\ref{sec:mock_generation}).
Figure~\ref{fig:profile_power} shows the discrete Fourier power spectrum of the undemodulated 8--21~keV pulse profile with 32 phase bins, i.e., the profile to which the templates in figure~\ref{fig:pulse_template_profiles} were fitted.
The power of the $k$th harmonic is defined as
\begin{equation}
  P_k=\frac{2}{N}\left|\sum_{j=0}^{31}c_j\exp\left(-\frac{2\pi i jk}{32}\right)\right|^2,
  \label{eq:profile_power}
\end{equation}
where $c_j$ is the number of events in the $j$th phase bin, $N=2693$ is their total, and $k$ runs from 1 to the Nyquist wavenumber, 16.
If the profile contained Poisson noise alone, $P_k$ with $k<16$ would follow a $\chi^2$ distribution with two degrees of freedom, which has a mean of 2 and exceeds 4.61 and 9.21 with probabilities of 10\% and 1\%, respectively (the Nyquist term has the same mean).
A power $P_k$ corresponds to an amplitude of $\sqrt{2P_k/N}$ relative to the mean count rate.

The fundamental has $P_1=50.6$, or an amplitude of 19\%, and is highly significant.
All the higher harmonics, in contrast, are below the 10\% level, so that none of them is individually significant; this agrees with $\chi^2_\nu<1$ obtained for all the templates in figure~\ref{fig:pulse_template_profiles}.
Among them, the fourth harmonic has the largest power, $P_4=4.4$, which noise alone exceeds with a probability of 11\%.
Because the profile nevertheless appears non-sinusoidal, we include the harmonics up to the fourth, and adopt $K_{\rm tpl}=4$ as the fiducial template.

\section{Parameters at the maxima of the mock scans}
\label{app:noise_peak}

\begin{figure}[tbp]
  \centering
  \includegraphics[width=\columnwidth]{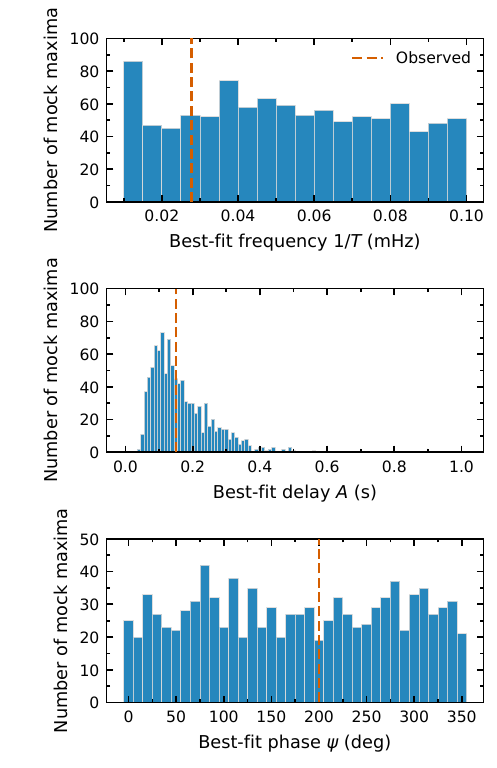}
  \caption{\raggedright Best-fit parameters at the maximum of $\Delta Z^2_7$ over 10--100~ks in each of the 1000 mock lists of the $K_{\rm tpl}=4$ null model.
    Top: modulation frequency $1/T$.
    Middle: delay amplitude $A$.
    Bottom: modulation phase $\psi$.
    Vertical dashed lines mark the observed values ($T_\ast=35.9$~ks, $A_\ast=0.15$~s, $\psi_\ast=200^\circ$).}
  \label{fig:noise_peak_diagnostics}
\end{figure}

This appendix examines the parameters ($T$, $A$, and $\psi$) at which the mock lists, which contain no PPM, give their maxima of $\Delta Z^2_7$, and compares them with those of the observed maximum.
Figure~\ref{fig:noise_peak_diagnostics} shows the best-fit $1/T$, $A$, and $\psi$ at the maximum of $\Delta Z^2_7$ over 10--100~ks for each of the 1000 mock lists of the $K_{\rm tpl}=4$ null model.
These maxima are produced by statistical fluctuations alone, so their distributions show where the search tends to find spurious modulations.

Apart from an excess in the lowest-frequency bin ($T\gtrsim67$~ks), the maxima are distributed approximately uniformly in modulation frequency over the searched range, 0.01--0.1~mHz.
The uniformity is expected because the frequency resolution of the search is set by the time span of the data, $1/(148.6~{\rm ks})\simeq6.7\times10^{-3}$~mHz, independently of $T$; the 10--100~ks range thus contains about 13 resolution elements.
It also indicates that the observing windows do not strongly favor particular modulation periods in this range.

For 90\% of the lists, the best-fit amplitude lies between 0.07 and 0.33~s, with the most frequent value near 0.11~s.
This can be understood qualitatively: a correction of amplitude $A$ shifts the phase of the $k$th harmonic by up to $kA/P$ cycles.
For $A\ll0.1$~s, these shifts are small and change $Z_7^2$ little, whereas for $A\gtrsim0.3$~s, the fundamental, which carries most of the pulse power, is shifted by more than 0.14 cycles and the pulse is smeared.
The modulation phase $\psi$ is distributed approximately uniformly, as expected for fluctuations without a preferred phase.

The observed values, $T_\ast=35.9$~ks ($1/T_\ast=0.028$~mHz), $A_\ast=0.15$~s, and $\psi_\ast=200^\circ$, all lie within the bulk of these distributions.
The parameters of the observed maximum are therefore typical of noise maxima, and the observed modulation is distinguished from them only by its height, $\Delta Z^2_7$, whose false-alarm probability is evaluated in subsection~\ref{sec:significance}.

\bibliographystyle{apj}
\bibliography{example}

\end{document}